\documentclass[11pt]{article}
\usepackage[margin=1in]{geometry}
\usepackage[T1]{fontenc}
\usepackage{lmodern}
\usepackage{amsmath,amssymb,amsthm,mathtools}
\usepackage{microtype}
\usepackage{enumitem,booktabs}
\usepackage[hidelinks]{hyperref}
\usepackage[nameinlink,noabbrev]{cleveref}
\numberwithin{equation}{section}
\newtheorem{theorem}{Theorem}[section]
\newtheorem{lemma}[theorem]{Lemma}
\newtheorem{proposition}[theorem]{Proposition}

\theoremstyle{definition}
\newtheorem{definition}[theorem]{Definition}
\theoremstyle{remark}

\newcommand{\ColIso}{\operatorname{ColIso}}
\newcommand{\supp}{\operatorname{supp}}
\newcommand{\own}{\operatorname{own}}
\newcommand{\NN}{\mathbb N}
\newcommand{\QQ}{\mathbb Q}
\newcommand{\rootnode}{r}
\newcommand{\bet}{\mathcal T}
\newcommand{\loc}{L}
\newcommand{\up}{\preceq}
\newcommand{\doi}[1]{\href{https://doi.org/#1}{doi:#1}}

\title{Monotone Bounded-Width Algebraic Branching Program Complexity of Coloured Graph Isomorphism Polynomials}
\author{Balagopal Komarath, Rohit Narayanan \\ IIT Gandhinagar}
\date{}
\begin{document}

\maketitle

\begin{abstract}
We characterize the monotone bounded-width algebraic branching program (ABP) complexity of coloured graph isomorphism polynomials.
Our characterization uses an alternative restriction of baggy elimination trees, which was introduced by Komarath and Narayanan (2026) to characterize the monotone bounded-depth formula complexity of these polynomials.
For a fixed finite simple connected graph $H$ with at least two edges and a fixed integer $k\ge3$, we prove that the width-at-most-$k$ monotone ABP complexity of this polynomial family is $\Theta_{H,k}(n^{\gamma_k(H)})$, where $\gamma_k(H)$ is the minimum cost of a baggy elimination tree of $H$ with root rank at most $k$.

As applications, we show that for every fixed product depth $\Delta\ge1$, there are constant-degree coloured isomorphism polynomial families with small monotone formulas of product depth $\Delta$ that require an arbitrarily large fixed-power increase in size at ABP width $2\Delta+1$, whereas width $2\Delta+2$ suffices to match the formula-size bound.
We also prove that for every fixed $w\ge3$, there are coloured isomorphism polynomial families of fixed connected graphs for which reducing the monotone ABP width from $w+1$ to $w$ requires an arbitrarily large fixed-power increase in size.
\end{abstract}


\section{Introduction}

A central question in algebraic complexity is how graph structure influences the complexity of computing its associated polynomial. 
While a direct approach enumerates all vertex assignments, exploiting the graph's structure can enable more efficient computation by combining smaller subcomputations.

The relationship between graph structure and monotone arithmetic complexity has been studied extensively. 
Komarath, Pandey, and Rahul~\cite{KPR23} established structural characterizations of graph homomorphism and coloured isomorphism polynomials, relating treewidth, pathwidth, and treedepth to the complexity of monotone arithmetic circuits, algebraic branching programs, and formulas. 
Bhargav, Chen, Curticapean, and Dwivedi~\cite{BCCD25} extended this approach to bounded-depth computations. 
They characterized the size of bounded depth~$\Delta$ monotone circuits and bounded length~$\Delta$ ABPs in terms of pruned $\Delta$-treewidth and pruned $\Delta$-pathwidth. 
Komarath and Narayanan introduced baggy elimination trees to characterize monotone formula size at bounded product depth \cite{KN26}. 

Monotone algebraic branching programs occupy an intermediate position between monotone formulas and monotone arithmetic circuits.
Classical lower bounds of Snir separate monotone formulas from monotone ABPs~\cite{Snir80}, while Hrube\v{s} and Yehudayoff established a superpolynomial separation between monotone ABPs and monotone circuits~\cite{HY16}.

Restricting the width of an ABP raises a different question.
An unrestricted ABP may achieve small size by maintaining many intermediate computations simultaneously.
Bounding its width limits this resource and raises a natural question: how much additional computation is needed when fewer values can be retained at once?
A characterization of unrestricted ABP size does not answer this question, since an efficient construction may use width growing with the input.
Studying bounded width therefore reveals a finer aspect of algebraic complexity: the tradeoff between simultaneous storage and total computation, and the graph structure that governs this tradeoff.

In the general arithmetic setting, Ben-Or and Cleve showed that polynomial-size formulas can be simulated by polynomial-size width-three ABPs~\cite{BC92}.
Consequently, every fixed width at least three characterizes the same polynomial-size class.
Allender and Wang showed that width two is strictly weaker: even certain quadratic polynomials cannot be computed by width-two ABPs of any size~\cite{AW16}.

Arvind, Joglekar, and Srinivasan established an infinite constant-width hierarchy for monotone arithmetic circuits.
Their idea of bounded width \emph{staggered} circuits of width w is identical to the idea of a straight-line program with w registers~\cite{AJS09}. 
For monotone single-source/single-sink ABPs, Bl\"aser et al.\ proved that approximation preserves the minimum width in their model~\cite{BIMPS20}.
More recently, D\"orfler and Rogovskyy established a strict hierarchy between consecutive constant widths for monotone ABPs using iterated matrix multiplication~\cite{DR26}.
These results motivate a quantitative structural question: for a fixed pattern graph $H$ and a prescribed width $w$, what determines the minimum size of a width-$w$ monotone ABP computing its coloured isomorphism polynomial?

We equip the baggy elimination tree (BET) defined in \cite{KN26} with edge tokens and a recursive
rank. The parameter $\gamma_k(H)$ is the least cost of a BET with root
rank at most $k$. Our main theorem states that, for a fixed connected
pattern with at least two edges and fixed $k\ge3$, the minimum size of a
width-$k$ monotone layered ABP for $\ColIso_{H,n}$ is
$\Theta_{H,k}(n^{\gamma_k(H)})$.

Our characterization also yields quantitative separations between these models.
For every fixed product depth $\Delta\ge1$ and integer $r\ge2$, we construct a fixed tree $H$ whose coloured isomorphism polynomial has a monotone formula of product depth $\Delta$ and size $O_{\Delta,r}(n^{\Delta+1})$, whereas every width-$(2\Delta+1)$ monotone ABP requires size $\Omega_{\Delta,r}(n^{r(\Delta+1)})$.
At width $2\Delta+2$, an ABP matches the formula-size bound.
We further obtain a hierarchy at every pair of consecutive widths: for every fixed $w\ge3$ and $r\ge2$, there are a fixed connected graph $H$ and a constant $c>0$ such that $S_{w+1}(H,n)=O_{w,r}(n^c)$ but $S_w(H,n)=\Omega_{w,r}(n^{rc})$.
Thus, even for fixed-pattern polynomials of constant degree, reducing the width by one can require an arbitrarily large fixed-power increase in size.

\section{Preliminaries}\label{sec:prelim}

Throughout, $H=(V,E)$ is a finite simple connected graph with $h=|V|$ and $d=|E|\ge2$.
A pendant vertex is a vertex of degree one.
For $v\in V$, let $E_H(v)$ denote its set of incident edges.
For $F\subseteq E$, define
\begin{equation}\label{eq:boundary}
 \partial F=\{v\in V:E_H(v)\cap F\ne\varnothing
                    \text{ and }E_H(v)\setminus F\ne\varnothing\}.
\end{equation}
Every nonempty proper edge set has nonempty boundary: otherwise no edge of $F$ could be connected by an edge-adjacency chain to an edge outside $F$, contrary to connectedness.

Let $[n]=\{1,\ldots,n\}$, with $n\ge1$.
Orient each pattern edge once to distinguish its two indices.
The variables are $x_{uv,i,j}$, one for each oriented pattern edge $uv$ and each $(i,j)\in[n]^2$.
The colored isomorphism polynomial is
\begin{equation}\label{eq:coliso}
 \ColIso_{H,n}
 =\sum_{\phi:V\to[n]}\prod_{uv\in E}
       x_{uv,\phi(u),\phi(v)}.
\end{equation}
Each pattern vertex is a distinct color, so there is no additional injectivity condition on its numerical host index.
Because $H$ has no isolated vertices, distinct assignments give distinct monomials.
Thus \eqref{eq:coliso} has exactly $n^h$ monomials, all with coefficient one.

\begin{definition}[Monotone ABPs]\label[definition]{def:abp}
A monotone algebraic branching program is a directed graph with layers $V_0,\ldots,V_L$, with $V_0=\{s\}$ and $V_L=\{t\}$, and edges only from $V_i$ to $V_{i+1}$.
Each edge is labeled by one input variable or a scalar in $\QQ_{\ge0}$.
There is at most one edge between any specified pair of vertices.
Its polynomial is the sum of the products of labels on its $s$--$t$ paths.
Its width is $\max_i|V_i|$, and its size is its number of edges.
\end{definition}

Unused vertices and zero edges can be removed.
In a \emph{productive} ABP every retained edge and vertex lies on an $s$--$t$ path of positive weight.
Pruning preserves the computed polynomial and cannot increase size or width.
Let $S_k(H,n)$ be the minimum size of a width-at-most-$k$ ABP computing \eqref{eq:coliso} exactly, or $\infty$ if none exists.

A \emph{register} is a physical position in a layer, whose value is the sum of the weights of all source-to-position paths.
Registers in this paper contain polynomials.

For a rooted tree $T$, write $a\up b$ when $a$ is an ancestor of $b$, allowing equality.
The root is $\rootnode$, and $T_a$ is the subtree rooted at $a$.

\begin{definition}[Bag-and-token BET]\label[definition]{def:bet}
A baggy elimination tree for $H$ is a triple
\[
  \bet=(T,(B_a)_{a\in V(T)},\tau)
\]
satisfying the following conditions.
\begin{enumerate}[label=\textup{(\roman*)}]
\item The bags $B_a$, which may initially be empty, are pairwise disjoint and have union $V$.
Write $\own(v)$ for the unique bag containing $v$.
\item The map $\tau:E\to V(T)$ places each edge token exactly once.
For every $uv\in E$, $\own(u)\up\tau(uv)$ and $\own(v)\up\tau(uv)$
\item Every subtree $T_a$ contains at least one edge token.
\end{enumerate}
Let $\loc_a=\tau^{-1}(a)$ be the set of local tokens.
The cost is
\begin{equation}\label{eq:cost}
 c(\bet)=\max_{e\in E}
       \sum_{a\up\tau(e)}|B_a|.
\end{equation}
\end{definition}

Condition (iii) excludes computations with no factor.
It also gives
\begin{equation}\label{eq:cost-allnodes}
 c(\bet)=\max_{a\in V(T)}
       \left|\bigcup_{b\up a}B_b\right|,
\end{equation}
since any node has a token in its subtree.
Token legality implies that the endpoint owners of every edge are comparable.
We consider BETs with no unary nodes.
As shown in Appendix~\ref{app:canonical}, allowing unary nodes gives the same minimum cost at any fixed rank bound, since canonical reduction eliminates them without increasing cost or rank.

\begin{definition}[Rank: a recursive definition]\label[definition]{def:rank}
Let $a$ have $p$ children, with ranks $r_1\ge\cdots\ge r_p$, and put $\ell_a=|\loc_a|$.
Define
\begin{equation}\label{eq:rank}
 \rho(a)=
 \begin{cases}
  2,&p=0,\ \ell_a=1,\\
  3,&p=0,\ \ell_a\ge2,\\
  r_1+1,&p=2,\\
  \max\{r_1+1,r_3+2\},&p\ge3.
 \end{cases}
\end{equation}
Set $\rho(\bet)=\rho(\rootnode)$ and
\begin{equation}\label{eq:gamma}
 \gamma_k(H)=
 \min\{c(\bet):\bet\text{ is a BET for }H,\ \rho(\bet)\le k\},
\end{equation}
with the minimum of the empty set interpreted as $\infty$.
\end{definition}

Rank gives a width budget for the recursive evaluation in the proof of the upper bound in Theorem~\ref{thm:main}.


\section{Characterizing monotone bounded width ABPs}

\begin{theorem}[Main theorem]\label{thm:main}
Let $H$ be a fixed finite simple connected graph with at least two edges.
For every fixed integer $k\ge3$,
\begin{equation}\label{eq:main}
 S_k(H,n)=\Theta_{H,k}\!\left(n^{\gamma_k(H)}\right).
\end{equation}
More precisely, there are constants $C,E>0$, depending only on $H,k$, such that every width-at-most-$k$ monotone ABP of size $s$ whose support is $\supp(\ColIso_{H,n})$ satisfies
\begin{equation}\label{eq:main-count}
 n^h\le Cs\,n^{h-\gamma_k(H)}+En^{h-1}.
\end{equation}
\end{theorem}

\begin{proof}[Proof of the upper bound in \cref{thm:main}]
We construct the ABP by following the BET recursively.
We first write the arithmetic expression at each bag, summing over assignments to its vertices and combining the local edge factors with the contributions of its children.
We evaluate each subtree by adding its contribution to an accumulator while preserving its input.
We describe this update first for terminal nodes and then for internal nodes, showing that the rank bounds the number of registers needed.
We then implement these register operations using ABP edges and count the instructions to show that a BET of cost $c$ gives size $O_{\bet,k}(n^c)$.
By \cref{prop:reduction}, we may assume that the BET is reduced canonical, since canonical reduction increases neither its cost nor its rank.

Each edge token is already placed at its deeper endpoint owner, or at the common owner if both endpoints belong to the same bag.

For a node $a$, let $M_a$ be the product of the variables corresponding to its local edges.
Its value depends on the assignments to $B_a$ and the relevant ancestor bags.

Fix an assignment $\alpha$ to the strict ancestor bags of $a$.
Let $F_a(\alpha)$ be the polynomial computed by its subtree with these assignments fixed.
Then
\begin{equation}\label{eq:bag}
  F_a(\alpha)
  =
  \sum_{\beta:B_a\to[n]}
       M_a(\alpha,\beta)
       \prod_{b\text{ child of }a}
          F_b(\alpha\cup\beta).
\end{equation}
Here $\alpha\cup\beta$ assigns all strict ancestor bags of each child $b$.

Since the bags partition $V(H)$, choosing an assignment to every bag is equivalent to choosing $\phi:V(H)\to[n]$.
Each edge is placed exactly once, so each assignment contributes precisely its corresponding monomial.
The root expression is therefore $\ColIso_{H,n}$.

To evaluate the recurrence in \eqref{eq:bag}, we use an update that accumulates the contribution of a subtree.
We prove by induction that a node $a$ of rank $q$ can implement
\begin{equation}\label{eq:interface}
  Y\longleftarrow Y+X F_a(\alpha)
\end{equation}
while preserving $X$, using at most $q$ registers in total.
Here $X$ and $Y$ are the polynomials represented by two distinct ABP states, and $Y$ is an accumulator that may initially be zero.

For the base case, let $a$ be terminal.
Every edge incident with its bag is placed at $a$.

First suppose $B_a=\{v\}$, where $v$ is pendant.
Fixing the ancestor assignments determines the other endpoint of its unique incident edge.
Each choice of an index $i\in[n]$ for $v$ therefore contributes one variable $x_i$, giving
\[
  F_a(\alpha)=\sum_{i=1}^n x_i.
\]
Repeated updates $Y\longleftarrow Y+x_iX$ implement the interface using only the two registers for $X$ and $Y$.

Otherwise, the bag has at least two incident edges.
Indeed, a bag with only one incident edge must be a singleton pendant bag or contain an isolated edge component.
Connectedness and $d\ge2$ exclude the latter.

For each assignment to $B_a$, the local factor is therefore a product of at least two variables.
For a factor $xy$, compute
\[
  Z\longleftarrow xX,
  \qquad
  Y\longleftarrow Y+yZ.
\]
For a longer product, multiply the intermediate variables into $Z$ before the final update.
Repeating this for every assignment implements the interface with three registers $X,Z,Y$.

These are exactly the two terminal rank cases.

For the inductive step, let $a$ have $p\ge2$ children, ordered by rank $r_1\ge r_2\ge\cdots\ge r_p$.
Fix an assignment $\beta:B_a\to[n]$.
We must add
\[
  X\,M_a(\alpha,\beta)
  \prod_{i=1}^p F_{b_i}(\alpha\cup\beta)
\]
to $Y$, retaining $X$ for subsequent assignments.

We process $b_1$ first, then $b_3,\ldots,b_p$ if present, and $b_2$ last.
Thus the two largest-rank children are processed first and last, where fewer external values must be retained.

For the first child, initialize $Z=0$ and invoke its interface:
\[
  Z\longleftarrow Z+XF_{b_1}(\alpha\cup\beta).
\]
The child uses at most $r_1$ registers, including $X$ and $Z$.
Carrying the parent accumulator $Y$ alongside it requires at most $r_1+1$ registers.

Next, multiply $M_a(\alpha,\beta)$ into $Z$, one variable at a time.
These multiplications are performed in place.

For an interior child $b_i$, with $3\le i\le p$, initialize $Z'=0$ and invoke
\[
  Z'\longleftarrow Z'+ZF_{b_i}(\alpha\cup\beta).
\]
The child interface uses at most $r_i$ registers, including its input $Z$ and output $Z'$.
Both $X$ and $Y$ must be carried separately, giving at most $r_i+2$ registers.
Afterwards, discard the old $Z$ and use $Z'$ as the running product.

For the last child $b_2$, invoke its interface directly with the running product as input and $Y$ as output:
\[
  Y\longleftarrow Y+ZF_{b_2}(\alpha\cup\beta).
\]
Only $X$ must be carried separately, so this step uses at most $r_2+1$ registers.

Since $r_1\ge r_2$, the first and last steps together require at most $r_1+1$ registers.
Every interior child has rank at most $r_3$.
Hence the whole computation uses at most
\[
  \begin{cases}
    r_1+1, & p=2,\\
    \max\{r_1+1,r_3+2\}, & p\ge3.
  \end{cases}
\]
These are exactly the internal rank rules from Definition~\ref{def:rank}.

Repeating the computation for every assignment $\beta:B_a\to[n]$ accumulates all terms in \eqref{eq:bag} while preserving $X$, proving the interface statement for $a$.

We realize the register operations as layers of the ABP.
A carried value uses an edge labelled $1$, and multiplication by a variable uses a variable-labelled edge.
An update $Y\longleftarrow Y+xX$ uses a scalar-one edge from the old $Y$-state and a variable-labelled edge from the $X$-state to the new $Y$-state.
Their sources are distinct, so no parallel edges are introduced.
Other live values are carried by scalar-one edges.

A zero accumulator is initialized by a scalar-zero edge from an existing state in the preceding layer.
It therefore represents zero without introducing another source.
Initially, edges labelled $1$ and $0$ from the unique source create $X=1$ and $Y=0$.
At the end, connect the output accumulator to the unique sink by a scalar-one edge and any other remaining states by scalar-zero edges.
Any state discarded earlier can also be carried to the sink by scalar-zero edges, reusing the next layer's accumulator state as the target of the first such edge so that the width bound stays the same.

Thus every label is an individual variable or a nonnegative scalar, every layer has at most $\rho(\bet)$ states, and the construction has a unique source and sink and no parallel edges.

To bound the size of the ABP, we count the instructions across all calls to the register computation.
The computation at a node $a$ is invoked once for each assignment to its strict ancestor bags, and each invocation enumerates all assignments to $B_a$.
Writing
\[
  s_a=\sum_{b\up a}|B_b|,
\]
there are $n^{s_a}$ such assignments, with $s_a\le c(\bet)$ by \eqref{eq:cost-allnodes}.

For fixed $\bet$, each assignment requires only a constant number of local instructions, with instructions within recursive child calls counted at those children.
Thus the instructions associated with $a$ number $O_{\bet}(n^{c(\bet)})$.
Summing over the finitely many nodes gives the same bound for the whole construction.

Each instruction uses an ABP layer.
Such a layer has at most $\rho(\bet)$ states and at most $\rho(\bet)^2$ edges to the next layer.
The total number of edges is therefore $O_{\bet}(n^{c(\bet)})$.

Taking a minimum-cost BET among those of rank at most $k$ gives $S_k(H,n)=O_{H,k}(n^{\gamma_k(H)})$, the upper bound in Theorem~\ref{thm:main}.
\end{proof}

\bigskip
We now build the ingredients for achieving the lower bound.

\smallskip

Fix a connected simple graph $H=(V,E)$ with $h=|V|$ and $d=|E|\ge2$.
Let $A$ be a width-at-most-$k$ monotone ABP of size $s$ whose output support is $\supp(\ColIso_{H,n})$, where $k\ge3$.
Prune $A$ so that every remaining node and edge lies on a positive source-to-sink path.

We prove the lower bound by counting how many monomials can be assigned to one written variable occurrence.
Three lemmas give the argument.
First, we represent the ABP's support by an expression with $O_{H,k}(s)$ written occurrences.
Next, we extract a BET of rank at most $k$ from each full-colour parse.
Finally, we show that an occurrence fixes the vertex indices along its BET chain.
Choosing an occurrence on a maximum-cost chain therefore fixes at least $\gamma_k(H)$ indices, so it can account for at most $n^{h-\gamma_k(H)}$ monomials.
This is the bottleneck used in the count.
We handle top-level products with several factors separately.

We begin with the information retained by ABP states.
Every productive state has a fixed set of processed edge colours: fixing a positive suffix determines the colours of every prefix.
The same argument fixes the indices of vertices incident with both processed and unprocessed edges.
States connected by positive scalar edges share this information.
Group them into undirected scalar components.
Each component occupies an interval of layers, and at most $k$ components are present on any layer.
Appendix~\ref{app:expression} gives the details.

We use expressions to describe supports: sums represent unions, and products allow independent choices of monomials from their factors.
Each nested subexpression has two component endpoints and a fixed nonempty set of edge colours.
It is a sum of products of original variable occurrences and smaller subexpressions, with consecutive factors sharing an endpoint.
Identity factors are omitted.

Each nested subexpression also records a layer interval:
\begin{enumerate}
 \item Both endpoints are present throughout the interval.
 \item Child intervals lie inside the parent interval.
 \item Every original variable occurrence used in the subexpression joins layers inside its interval.
 \item If the subexpression contains at least two colours, its interval contains an original ABP node whose processed-edge set lies strictly between those of its endpoints.
\end{enumerate}
The whole expression is a list of products of these factors.
The empty list represents zero, and the empty product represents one.
Every repeated use of a variable occurrence is counted as a separate written copy.

\begin{lemma}[Expression with bounded copying]\label[lemma]{lem:simple-normalization}
There are constants $T,C>0$, depending only on $H,k$, such that an expression representing exactly $\supp(\ColIso_{H,n})$ has at most $T$ top-level product terms and at most $Cs$ written variable occurrences, satisfying the properties above.
\end{lemma}
The construction and copying bound are proved in Appendix~\ref{app:expression}.
The copying bound controls how many occurrences can receive charges.
The interval properties serve a different purpose: they retain the information needed to compare the rank of an extracted BET with the original ABP width.

We next obtain the tree that determines where to charge a monomial.
A parse specifies the bags and tokens; its persistent endpoints provide the width certificate.
The DP records the same choices and their cost, allowing comparison with the optimum $\gamma_k(H)$.

\begin{lemma}[A parse gives a bounded-rank BET]\label[lemma]{lem:parse-bet}
Every parse of a full-colour subexpression supplied by \cref{lem:simple-normalization} gives a legal token BET of rank at most $k$.
Its associated DP derivation has the same cost $c$, and
\[
 c\ge D_k(E,V)=\gamma_k(H).
\]
\end{lemma}

\begin{proof}

Choose a parse of a full-colour subexpression by selecting one product at each sum and keeping all its factors.
At each selected product, its direct variable factors become local tokens with colour set $L$, and its nested subexpressions become children with colour sets $F_1,\ldots,F_p$.
The current colour set is the disjoint union $F=L\mathbin{\dot\cup}F_1\mathbin{\dot\cup}\cdots\mathbin{\dot\cup}F_p$.

The DP state $(F,U)$ records these colours and the vertices $U$ still to be assigned, starting at $(E,V)$.
Pass each vertex of $U$ whose incident colours all lie in one $F_i$ to that child, forming its set $U_i$, and place the remaining vertices in the current bag $S$.
This places each vertex at the deepest selected subexpression containing all its incidences.
Suppress unary nodes with no local tokens, which pass every vertex to their child.

These choices partition the vertices into bags and the edges into tokens, and each child state contains all incidences of the vertices passed to it.
Thus the choices are legal DP choices once the budgets are certified.
Each vertex owner is an ancestor of all its incident tokens, and each subtree contains a token because its colour set is nonempty, so the same choices form a legal token BET.
The cost of both objects is the maximum bag-size sum along a path to a token, computed at each node by
\[
 c=|S|+\max\{0,c_1,\ldots,c_p\},
\]
where $c_i$ are the child costs.

We have established the bag and token conditions and identified the cost.
To complete the proof, we certify the width budgets using the endpoint components that remain present during each subcomputation.

For a selected subexpression $Q$, let $\mathcal A(Q)$ be the distinct processed-edge sets of the endpoints of $Q$ and all its ancestor subexpressions.
All these endpoints persist throughout the layer interval of $Q$.
Distinct processed-edge sets require distinct components, so $|\mathcal A(Q)|\le k$.
Assign the budget $b(Q)=k+2-|\mathcal A(Q)|$.
The full-colour root has endpoint sets $\varnothing,E$, so its budget is $k$.

After suppressing unary wrappers with no local token, a child is a proper part of the parent's colour set.
Ancestor endpoint sets cannot lie strictly between the parent's endpoint sets.
An end child shares one endpoint with its parent and consumes one additional endpoint, while an interior child consumes two.
Only the first and last factors can supply end children, so at most two children have budget $b(Q)-1$ and all others have budget $b(Q)-2$.

A one-token terminal needs budget two.
A terminal with at least two tokens has an intermediate original node in its layer interval.
Its processed-edge set is absent from $\mathcal A(Q)$, so $|\mathcal A(Q)|+1\le k$, giving budget at least three.

These are the DP budget rules corresponding to the BET rank recurrence.

Let $D_b(F,U)$ be the minimum cost of a legal DP derivation of $(F,U)$ with root rank at most $b$.
Appendix~\ref{app:dp-lower-bound} states its recurrence and proves $D_k(E,V)=\gamma_k(H)$.
The parse above supplies one feasible derivation with root budget $k$.
If its cost is $c$, then
\begin{equation}\label{eq:parse-dp-cost}
 c\ge D_k(E,V)=\gamma_k(H).
\end{equation}

\end{proof}

The preceding lemma ensures a chain of cost at least $\gamma_k(H)$ in every extracted BET.
For counting, we also need the indices on that chain to remain fixed when other parse choices vary.
The next lemma gives precisely this property for a fixed written occurrence.

\begin{lemma}[An occurrence fixes its chain indices]\label[lemma]{lem:occurrence-pinning}
Fix a written variable occurrence $o$ in a full-colour subexpression.
The union $Z(o)$ of the bags on its root-to-token chain is the same in every parse using $o$.
All monomials represented by these parses agree on the indices of the vertices in $Z(o)$.
Hence there are at most $n^{h-|Z(o)|}$ such monomials.
\end{lemma}

\begin{proof}

Consider a selected product $Q=G_1\cdots G_m$ and fix all choices outside it.
Since every factor is nonempty, every independent choice of one monomial from each $G_i$ extends to a valid full monomial.

If two factors contain incidences of a vertex $v$, fix one factor and vary the other.
Consistency forces every choice to use the fixed factor's index at $v$.
Reversing their roles shows that both factors use one fixed common index.
Every other incident factor must agree with that index as well.
A direct variable factor fixes its endpoint indices immediately.

Now choose a written variable occurrence $o$ in a reference parse.
Let $Z(o)$ be the vertices in the bags on the chain from the root to the node carrying $o$.

For $v\in Z(o)$, consider the product where $v$ entered its bag.
Either an incident token is local there, or incidences occur in at least two child factors, since otherwise the DP would have passed $v$ to one child.
Thus that selected product fixes $v$'s index.

Every parse using the same written occurrence $o$ selects this same product, because $o$ has a unique syntactic path to the expression root.
The same syntactic path also gives the same ancestor bags, since each bag is determined by its selected product and the vertices passed down by the preceding products.
Choices within sibling factors leave these bags and indices fixed.
Any incidences outside that product must agree, since the complete monomial is valid.
Therefore one written occurrence fixes all indices in its reference set $Z(o)$.

There are at most $n^{h-|Z(o)|}$ choices for the remaining indices, which proves the stated bound.
\end{proof}

We can now carry out the bottleneck count.
The extraction lemma locates an occurrence whose chain is sufficiently costly, and the pinning lemma bounds the number of monomials charged there.
The bounded-copy lemma supplies the total number of available occurrences.

\begin{proof}[Proof of the lower bound in \cref{thm:main}]

A full-colour top-level product with at least two positive factors partitions $E$ into nonempty parts.
Connectedness gives a vertex incident with two parts.
The product fixes that vertex's index, so it represents at most $n^{h-1}$ monomials.

For each monomial represented by a full-colour subexpression, choose a parse and a token on a maximum-cost chain.
Charge the monomial to its written occurrence $o$.
Then \eqref{eq:parse-dp-cost} gives
\[
 |Z(o)|=c\ge D_k(E,V)=\gamma_k(H).
\]

For every occurrence receiving a charge, fix one charged parse as its reference.
By \cref{lem:occurrence-pinning}, all other monomials charged to $o$ agree on the indices in the same set $Z(o)$, although their parses may differ away from the chain leading to $o$.
Hence each occurrence receives at most $n^{h-\gamma_k(H)}$ distinct monomials.

There are at most $T$ such top-level terms and at most $Cs$ written occurrences in the whole expression.
Every other nonzero top-level term has one full-colour subexpression as its factor, since $d\ge2$.
The charging argument therefore gives
\[
 n^h\le Tn^{h-1}+Cs\,n^{h-\gamma_k(H)}.
\]
Here the $n^h$ assignments give distinct monomials because $H$ has no isolated vertices.

For $n\ge\max\{1,2T\}$, the first term is at most $n^h/2$.
Rearranging yields
\[
 s\ge\frac{1}{2C}n^{\gamma_k(H)},
\]
which proves the lower bound in Theorem~\ref{thm:main}.
\end{proof}

\section{Separating bounded-depth formulas from bounded-width ABPs}
\label{sec:formula-abp-separation}

\begin{lemma}
Every monotone formula of size $s$ and product depth at most $\Delta$ has a monotone ABP of width at most $2\Delta+2$ and size $O_\Delta(s)$.
\end{lemma}

\begin{proof}
As in the proof of the upper bound in Theorem~\ref{thm:main}, we implement the update $Y\leftarrow Y+Xf$ while preserving $X$.
A variable or scalar uses two registers, and addition applies the updates for its summands in sequence using the same registers.
For a product, initialize a running product with $X$ and apply the factor updates in sequence, each time writing into a fresh zero accumulator.
Each factor update uses the running product as its input and preserves the outer $X$ and $Y$ in at most two additional registers.
After the last factor, add the running product to $Y$.
Each formula occurrence is processed once, with constant overhead per occurrence and per child, giving $O(s)$ layers and $O((\Delta+1)s)$ edges.
\end{proof}

We show that reducing this width by one can force an arbitrarily large fixed-power increase in size.

For $b\ge3$, let the full $b$-ary tree $T_{b,1}$ consist of a single vertex, and obtain $T_{b,h+1}$ by joining a new root to the roots of $b$ disjoint copies of $T_{b,h}$.
Every root-to-leaf path contains $h$ vertices, so the natural rooting gives $\operatorname{td}(T_{b,h})\le h$.
For $h\ge2$, deleting any vertex leaves an intact copy of $T_{b,h-1}$, so the treedepth recurrence for connected graphs gives $\operatorname{td}(T_{b,h})\ge 1+(h-1)=h$ by induction.

\begin{theorem}\label{thm:formula-abp-separation}
For fixed integers $\Delta\ge1$ and $r\ge2$, let $H=T_{b,\Delta+1}$, where $b=2r(\Delta+1)-1$.
Then $\ColIso_{H,n}$ has a monotone formula of product depth at most $\Delta$ and size $O_{\Delta,r}(n^{\Delta+1})$, and
\[
 S_{2\Delta+1}(H,n)=\Omega_{\Delta,r}(n^{r(\Delta+1)}),
 \qquad
 S_{2\Delta+2}(H,n)=\Theta_{\Delta,r}(n^{\Delta+1}).
\]
\end{theorem}

\begin{proof}
The natural singleton-bag BET of $H$ has cost $\Delta+1$ and BET-depth $\Delta$ in the sense of \cite{KN26}, since its terminal bags are pendant vertices and only the $\Delta$ internal levels contribute.
The formula characterization of \cite{KN26} gives the claimed formula upper bound.

We prove by induction on $h\ge2$ that
\begin{equation}\label{eq:full-tree-rank-bound}
 \gamma_{2h-1}(T_{b,h})\ge L,
 \qquad
 L=\left\lceil\frac{b+1}{2}\right\rceil.
\end{equation}
For $h=2$, the graph is $K_{1,b}$.
A BET of rank at most three either consists of one bag or has a root with two rank-two terminal children, each containing a single pendant vertex.
Its cost is therefore at least $b\ge L$.

For $h\ge3$, suppose a BET has rank at most $2h-1$ and cost $c<L$.
Mark its root bag and its child bags of rank $2h-2$.
By \eqref{eq:rank} there are at most two such children.
If the root bag has size $a\ge1$, the union $W$ of the marked bags satisfies
\begin{equation}\label{eq:marked-bag-bound}
 |W|\le a+2(c-a)\le2c-1.
\end{equation}
Every subtree remaining after deletion of the marked nodes has rank at most $2h-3$.

The graph contains $b$ vertex-disjoint copies of $T_{b,h-1}$.
If a copy avoids $W$, its connectedness and the comparability of edge endpoint owners place it in a single remaining subtree.
Intersect that subtree's bags with the copy and retain the inherited ranks as certificate labels.
Prune subtrees with no remaining vertices and splice out empty bags, starting by removing any empty root, which has only one nonempty child subtree by connectedness.
A child promoted past an empty bag is at least two rank units below its new parent.
Merge each unary node into its child, giving the merged node the higher of the two labels, which preserves all child inequalities and the cost bound.
Any terminal still labelled two comes from an original rank-two singleton pendant bag and remains pendant in the connected copy.
Thus canonical token placement gives a BET of the copy of rank at most $2h-3$ and cost at most $c$, contrary to induction.

Every copy must therefore meet $W$, giving $b\le |W|\le2c-1$ and contradicting $c<L$.
This proves \eqref{eq:full-tree-rank-bound}, and taking $h=\Delta+1$ gives $\gamma_{2\Delta+1}(H)\ge r(\Delta+1)$.
The lower bound follows from \cref{thm:main}.

Finally, the natural BET has terminal rank two, and each of its $\Delta$ branching levels adds two, so its root rank is $2\Delta+2$.
Every BET has cost at least the graph's treedepth, since expanding each bag into a chain gives an ordinary elimination tree.
Consequently $\gamma_{2\Delta+2}(H)=\Delta+1$, and \cref{thm:main} gives the matching size bound at width $2\Delta+2$.
\end{proof}

This recovers the inclusion of polynomial-size bounded-depth monotone formulas in polynomial-size constant-width monotone ABPs.
The strictness of this inclusion is established by D\"orfler and Rogovskyy~\cite[Corollary~5.8]{DR26}.
Our results concern finer size tradeoffs for fixed-pattern coloured isomorphism polynomials.

\section{A width hierarchy for monotone ABPs}
\label{sec:width-hierarchy}

\Cref{thm:formula-abp-separation} separates widths $2\Delta+1$ and $2\Delta+2$ using full $b$-ary trees, for which the exponent reaches the treedepth bound at width $2\Delta+2$.
To obtain even-to-odd separations, we use graphs without pendant vertices, which raises the terminal rank from two to three while retaining the natural singleton bags and their cost.

\paragraph{Closures of full trees.~\cite{NM06}}
Let $C_{b,h}=\operatorname{clos}(T_{b,h})$ be the graph obtained by joining every pair of distinct vertices that are comparable in the rooted tree order.
For $h\ge3$, the graph has no pendant vertices, since each leaf has at least two ancestors and each internal vertex has $b$ children.

\begin{theorem}
\label{thm:arbitrary-power-width-hierarchy}
For every fixed integer width $w\ge3$ and integer $r\ge2$, there are a fixed connected graph $H$ and a constant $c=c_{w,r}>0$ such that
\[
 S_w(H,n)=\Omega_{w,r}(n^{rc}),
 \qquad
 S_{w+1}(H,n)=O_{w,r}(n^c).
\]

The graph can always be chosen to be a full $b$-ary tree or the closure of one.
\end{theorem}

\begin{proof}
For odd $w$, apply \cref{thm:formula-abp-separation} with $\Delta=(w-1)/2$, which gives $c=(w+1)/2$.

For even $w\ge6$, we compare the BET costs of $C_{b,h}$ at widths $2h$ and $2h+1$ for $h\ge3$.
The natural singleton-bag BET has cost $h$ and rank $3+2(h-1)=2h+1$.
A root-to-leaf path induces a clique of size $h$, whose vertex owners must lie on one BET ancestor chain.
Thus every BET has cost at least $h$, and
\begin{equation}\label{eq:closure-efficient-rank}
 \gamma_{2h+1}(C_{b,h})=h
 \qquad(h\ge3).
\end{equation}

Restriction to a smaller closure can create pendant vertices, so let $\eta_k(G)$ be the minimum cost of a BET with the same internal rank rules as in \eqref{eq:rank} and rank three at every terminal.
For a graph without pendant vertices, $\eta_k(G)=\gamma_k(G)$.
Restriction to a connected induced subgraph with at least two edges cannot increase this modified rank or the cost.
The pruning and contractions used in the proof of \cref{thm:formula-abp-separation} preserve the child inequalities, and every retained label is at least three.

To bound the cost at width $2h$, we prove by induction on $h\ge2$ that $\eta_{2h}(C_{b,h})\ge L$, where $L=\lceil(b+1)/2\rceil$.
For $h=2$, the closure is the star $K_{1,b}$.
Under the modified rank rule, a BET of rank at most four has at most a root and two terminal children.
If its cost is $c$ and its root bag has size $a\ge1$, the number of vertices in its bags is at most $a+2(c-a)\le2c-1$, including the one-bag case.
Hence $b+1\le2c-1$, which implies $c\ge L$.

For $h\ge3$, suppose a BET has modified rank at most $2h$ and cost $c<L$.
Mark the root and its at most two children of rank $2h-1$.
As in \eqref{eq:marked-bag-bound}, their bags contain at most $2c-1$ vertices, and every remaining subtree has modified rank at most $2h-2$.
The graph contains $b$ vertex-disjoint copies of $C_{b,h-1}$.
If a copy avoids the marked bags, connectedness places it in one remaining subtree, and restriction gives a BET of modified rank at most $2h-2$ and cost at most $c<L$, contradicting induction.
Thus every copy meets the marked bags, forcing $b\le2c-1$, again a contradiction.
For $h\ge3$ the closure has no pendant vertices, so the bound for $\eta$ gives the bound for $\gamma$.

Fix integers $\Delta\ge3$ and $r\ge2$, and set $b=2r\Delta-1$ and $H=C_{b,\Delta}$.
The induction bound and \eqref{eq:closure-efficient-rank} give
\[
 \gamma_{2\Delta}(H)\ge r\Delta,
 \qquad
 \gamma_{2\Delta+1}(H)=\Delta.
\]
By \cref{thm:main},
\[
 S_{2\Delta}(H,n)=\Omega_{\Delta,r}(n^{r\Delta}),
 \qquad
 S_{2\Delta+1}(H,n)=\Theta_{\Delta,r}(n^\Delta).
\]

For $w=4$, we use the depth-three closure $G=C_{b,3}$, which has $b^2+b+1$ vertices and no pendant vertices.
A BET of rank at most four has at most a root and two terminal children, so the same bag-counting argument gives
\[
 \gamma_4(G)\ge\left\lceil\frac{b^2+b+2}{2}\right\rceil.
\]
For rank five, put the universal root in its own bag and put each of the $b$ child subtrees in one terminal bag.
Each terminal bag contains $b+1$ vertices and has rank three.
Since $b\ge3$, the root has rank five and the cost is $b+2$, giving $\gamma_5(G)\le b+2$.

For an integer $r\ge2$, choose $b=2r+1$ and put $c=2r+3$.
Then
\[
 \gamma_4(G)\ge2r^2+3r+2\ge rc,
 \qquad
 \gamma_5(G)\le c.
\]
By \cref{thm:main},
\[
 S_4(G,n)=\Omega_r(n^{rc}),
 \qquad
 S_5(G,n)=O_r(n^c).
\]
\end{proof}

\appendix
\section{Canonical reduction of BETs}\label{app:canonical}

For the reduction, we allow unary nodes and extend \eqref{eq:rank} by setting the rank of a unary node to its child's rank if it has no local tokens and to one more than its child's rank otherwise.

A \emph{rank certificate} is a labeling $K_a\in\NN$ that satisfies the corresponding terminal lower bounds and the child inequalities in \eqref{eq:rank}.
More explicitly, a unary node without a local token requires $K_{\mathrm{child}}\le K_a$.
At every other internal node, each child satisfies $K_b+1\le K_a$, and at most two children may fail $K_b+2\le K_a$.
Induction gives $\rho(a)\le K_a$.

\begin{definition}[Reduced canonical BET]\label[definition]{def:canonical}
A BET is reduced canonical if every bag is nonempty, there are no unary nodes, and every edge token is placed at the deeper of its two endpoint owners.
\end{definition}

\begin{proposition}[Canonical reduction]\label[proposition]{prop:reduction}
Every BET $\bet$ for $H$ admits a reduced canonical BET $\bet'$ with
\[
 c(\bet')\le c(\bet),\qquad
 \rho(\bet')\le\rho(\bet).
\]
Consequently, restricting \eqref{eq:gamma} to reduced canonical BETs does not change its value.
\end{proposition}
\begin{proof}
First contract every unary node with no local token into its child, merging the two bags.
The local tokens and the children of the child are unchanged, so the rank is unchanged.
Every surviving token path contains the same vertices as before, and the cost is unchanged.
After these contractions every tree edge decreases the intrinsic rank by at least one; at most two children at each node are only one rank unit below their parent.

The root bag is now nonempty.
If it were empty, no token could be local there, since both endpoints would be owned strictly below it.
Connectedness would put all vertex owners in a single child subtree.
No other child subtree could contain a token, contradicting Definition~\ref{def:bet}(iii).
A single child with no local token was already contracted.

Delete empty bags and attach each surviving node to its nearest surviving ancestor.
Keep its old rank as a certificate label.
A newly promoted child skips at least two original edges, so its label is at least two smaller than the new parent's label.
The at-most-two exception rule therefore survives.
Endpoint comparability survives as well.
Reassign every token to its deeper endpoint owner.
The ancestor-bag sum at any retained node is no larger than before, so \eqref{eq:cost-allnodes} bounds the cost.
Each retained node still has a token below it, since its nonempty bag contains a nonisolated vertex.

We check the labels of any newly terminal node.
In the tree after the first contraction step, a node of intrinsic rank two was a terminal with one token.
If its bag was nonempty, it was a singleton pendant bag.
Thus every surviving terminal that is not a singleton pendant has label at least three.
These labels are a valid certificate.

Finally contract any remaining unary node $a$ with child $b$, merging their bags and keeping the label of $a$.
A promoted grandchild has label at least two smaller than that of $a$.
If the merged node becomes terminal, its retained label is at least three.
Its ancestor-bag sum was already attained at $b$, and no other surviving sum increases.
Reassign tokens canonically after the contractions.
The resulting tree has the required properties.
\end{proof}

\section{Construction of the bounded-copy expression}\label{app:expression}

\subsection{State information and the auxiliary graph}

Every ABP node $q$ remembers a fixed set $P(q)$ of processed edge colours.
Indeed, fixing a positive suffix from $q$ forces every prefix to contain exactly the complementary colours.
Fixing a positive suffix also shows that $q$ fixes the index of every pattern vertex incident with both a processed and an unprocessed edge.

Join nodes connected by positive scalar edges into undirected scalar components.
Each component has the same processed-edge set and boundary indices throughout.
Its occupied layers form an interval, and at most $k$ components are present at any layer.

An original variable edge of colour $e$, from component $C$ to component $D$, satisfies
\[
 P(D)=P(C)\mathbin{\dot\cup}\{e\}.
\]
Its label agrees with the boundary assignments at its ends.
Boundary indices shared by its two ends also agree, as witnessed by a positive original path through that edge.

Consequently, any directed component path from the source component to the sink component gives a valid target monomial.
It uses every colour once, and the boundary assignments keep each vertex index consistent between its first and last incident colours.
The original times of these edges need not be increasing.

For bookkeeping, place a copy of each component at every layer of its lifetime and allow waiting between consecutive copies.
Keep each original variable edge at its original time.
This auxiliary graph contains the component image of every original path and still has at most $k$ states per layer.

\subsection{Recursive construction and copying bounds}

\begin{proof}[Proof of \cref{lem:simple-normalization}]
We construct expressions on a layer interval $I$, retaining a set $R$ of components present throughout it.
The induction parameter is $w=k-|R|$.
For every pair of boundary components, we maintain an expression covering all forward auxiliary paths between them.
Every generated term must also describe a component path, although it need not respect the original times.

Expressions on consecutive intervals are joined by matching the same intermediate component.
We distribute only top-level alternatives, leaving sums inside subexpressions intact.
A single transition has at most $k^2$ original variable occurrences, together with waiting terms.
Zero-length intervals use identity entries.

An entry between the same component at both boundaries is represented by the empty product when no colours are processed.
An entry between distinct components with the same processed-edge set is zero.
Thus zero-degree entries introduce no variable copies and no nested subexpressions.

\emph{Divide into blocks:}
At the current left boundary, choose a component outside $R$ whose last layer is latest.
Retain it as well and recurse until its last layer, or the end of $I$.
If the interval continues, append the next atomic transition to form a block.
If no component outside $R$ is present, use the next atomic transition alone.

The blocks partition the transitions of $I$.
Each recursive call has parameter $w-1$, and when $w=0$ all blocks are atomic.
A recursive interval of length zero contributes an identity before the outgoing transition.

\emph{A path cannot avoid $R$ for many blocks:}
A forward segment with no internal visit to $R$ crosses at most $B=d+2$ blocks.
Apart from its first and last blocks, every crossed block is traversed completely.

At the beginning of a completely traversed interior block, the path is in a component outside $R$.
Such a block therefore has a recursive part, possibly of length zero, and an outgoing atomic transition, since the segment traverses a later block.
By the choice of the latest last layer, all components outside $R$ present at the beginning of this block have ended by the end of its recursive part.
The appended transition therefore prevents crossing the whole block merely by waiting.

Each fully crossed interior block requires a variable edge.
There are at most $d$ such edges, proving the bound.
This also applies to prefixes, suffixes, and paths avoiding $R$ altogether.

\emph{Join short pieces:}
Multiply the expressions for every window of at most $B$ consecutive blocks.
For retained components $r,t$ with $P(r)\subsetneq P(t)$, pool all their window entries into one subexpression $F_{rt}$, omitting empty collections.

Its endpoints persist throughout $I$.
Its child intervals lie inside $I$, and its original variable occurrences join layers inside $I$.
If it uses at least two colours, the original head of the first variable occurrence on any represented component path provides the required intermediate node.

Every forward segment between consecutive distinct retained visits is covered by such a window, since waiting at its retained endpoints extends it to the window boundaries.

A complete forward path visits at most $d+1$ distinct retained components, in strictly increasing processed-edge sets.
For every possible nonempty sequence $r_1,\ldots,r_t$, assemble
\[
 \text{prefix}\cdot F_{r_1r_2}\cdots F_{r_{t-1}r_t}\cdot\text{suffix}.
\]
The prefix uses the first $\min\{B,M\}$ blocks and the suffix the last $\min\{B,M\}$, where $M$ is the number of blocks.
Waiting at retained endpoints supplies any necessary padding.
Identity prefixes and suffixes are allowed.

Distribute their top-level alternatives but keep the middle subexpressions intact.
When $M\le B$, also include the whole-window expression, covering paths that avoid $R$.
When $M>B$, no such forward path exists.

This proves coverage.
Every extra generated term is still a component path because its factors join at matching components, so every complete generated monomial is valid.
The prefix and suffix windows may overlap in time because validity of generated terms uses only their component endpoints.

\emph{Why copying stays bounded:}
By induction, every recursive entry has boundedly many top-level terms, and each original occurrence has boundedly many copies across all entries.
Appending one atomic transition preserves both bounds.

A short window contains at most $B$ blocks, so it also has boundedly many top-level terms per entry and boundedly many copies of any fixed original occurrence across its entries.
A fixed original occurrence belongs to one block, and that block belongs to at most $\sum_{j=1}^{B}j\le B^2$ short windows.
Pooling windows therefore copies this occurrence only boundedly many times.

There are at most $(k+1)^{d+2}$ retained-component sequences and at most $k^2$ boundary pairs.
Distributing the bounded prefix and suffix lists causes only another bounded copying factor.
The resulting top-level lists are bounded in length because each middle subexpression contributes a single factor.

These bounds depend only on $k,d,w$.
The number of alternatives inside a pooled subexpression may grow, while its number of copies of each fixed original occurrence remains bounded.

Applying the construction to the whole ABP with $R=\varnothing$ proves the lemma.
\end{proof}

\section{The DP and its BET interpretation}\label{app:dp-lower-bound}

This appendix makes explicit the dynamic program used in \cref{lem:parse-bet}.
Its role is to compare the cost of an extracted parse with the best cost allowed by the width budget.

\subsection{States and legal choices}

Fix a connected simple graph $H=(V,E)$ with at least two edges.
A state consists of a nonempty set $F\subseteq E$ and a set $U\subseteq V$ satisfying
\[
 E_H(v)\subseteq F\qquad(v\in U).
\]
The set $F$ contains the edge tokens handled by this subproblem.
The set $U$ contains the vertices still to be assigned within this subproblem.

A legal choice consists of a bag $S\subseteq U$, local tokens $L\subseteq F$, and child states $(F_1,U_1),\ldots,(F_p,U_p)$, with
\[
 F=L\mathbin{\dot\cup}F_1\mathbin{\dot\cup}\cdots\mathbin{\dot\cup}F_p,
 \qquad
 U=S\mathbin{\dot\cup}U_1\mathbin{\dot\cup}\cdots\mathbin{\dot\cup}U_p.
\]
Every child edge set is nonempty, and
\[
 E_H(v)\subseteq F_i\qquad(v\in U_i).
\]
Thus all incidences of a vertex passed to a child must remain in that child.

When $p=0$, necessarily $L=F$ and $S=U$.
When $p=1$, require $L\ne\varnothing$.
A unary node without a local token can be contracted by merging its bag with its child's bag, preserving both cost and rank as in \cref{prop:reduction}.

For a budget $b$, the permitted choices and child budgets are as follows.
\begin{itemize}
 \item If $p=0$, require $b\ge2$ when $|F|=1$, and $b\ge3$ when $|F|\ge2$.
 \item If $p=1$, give the child budget $b-1$.
 \item If $p=2$, give both children budget $b-1$.
 \item If $p\ge3$, choose two children to receive budget $b-1$, and give every other child budget $b-2$.
\end{itemize}

These conditions express the token-rank rules.
A one-token terminal has rank two and a terminal with several tokens has rank three.
With child ranks $r_1\ge\cdots\ge r_p$, an internal node has rank
\[
 \begin{cases}
 r_1+1, & p=1\text{ or }p=2,\\[2mm]
 \max\{r_1+1,r_3+2\}, & p\ge3.
 \end{cases}
\]

\subsection{The cost recurrence}

Let $D_b(F,U)$ be the minimum cost of a legal derivation of $(F,U)$ whose root rank is at most $b$.
Set $D_b(F,U)=\infty$ if no such derivation exists.

If the current bag is $S$ and the child costs are $c_1,\ldots,c_p$, its cost is
\[
 |S|+\max\{0,c_1,\ldots,c_p\}.
\]
This is the maximum bag-size sum along a path from the current node to an edge token.

Consequently,
\begin{equation}\label{eq:appendix-dp-recurrence}
 D_b(F,U)=
 \min_{\text{legal choices}}
 \left(
 |S|+\max\{0,D_{b_1}(F_1,U_1),\ldots,D_{b_p}(F_p,U_p)\}
 \right),
\end{equation}
where the child budgets obey the rules above.
With no children, the maximum is zero.
The minimum over an empty family is infinity.

Every child has a proper subset of the parent's edge set, so the recurrence terminates and depends only on the pattern graph and budget.

\subsection{Equality with the BET parameter}

By \cref{prop:reduction}, $\gamma_k(H)$ is the minimum cost among reduced canonical BETs of rank at most $k$.
In this form all bags are nonempty, there are no unary nodes, and a terminal has rank two exactly when its bag consists of a single pendant vertex.

\begin{proposition}[DP--BET equivalence]\label[proposition]{prop:appendix-dp-bet}
For every connected simple graph $H=(V,E)$ with at least two edges and every $k\ge3$,
\[
 D_k(E,V)=\gamma_k(H).
\]
Moreover, a legal derivation starting at $(E,V)$ and its associated token BET have exactly the same cost.
\end{proposition}

\begin{proof}
We prove both inequalities by translating between the two objects.

\emph{From a BET to a DP derivation:}
Take a reduced canonical BET of rank at most $k$.
Each edge token is at the deeper of its two endpoint owners, or at their common owner if both endpoints belong to the same bag.

At a node, use its bag as $S$, its local tokens as $L$, and its child subtrees as the child states.
Let $U_i$ contain the vertices owned in child subtree $i$, and $F_i$ its tokens.
Every edge incident with a vertex of $U_i$ has its token in that subtree.
Therefore $E_H(v)\subseteq F_i$ for $v\in U_i$, and the DP choices are legal.

The internal rank rules agree.
At a terminal, exactly one token occurs precisely when the bag is a singleton pendant vertex, as shown in Appendix~\ref{app:canonical}.
These terminal cases agree with the DP rules as well.

The maximum root-to-token bag sum is both the derivation cost and the BET cost.
Using a minimum-cost reduced canonical BET therefore gives
\[
 D_k(E,V)\le\gamma_k(H).
\]

\emph{From a DP derivation to a BET:}
Conversely, take a legal DP derivation starting at $(E,V)$.
Its bags partition $V$, and its local token sets partition $E$.
While a vertex remains unassigned, all its incident tokens follow it into the same child.
Therefore its owner is an ancestor of every incident token.

In particular, the two endpoint owners of an edge lie on the ancestor chain of its token.
Every subtree contains a token because its state has a nonempty edge set.
The derivation is consequently a legal token BET with the explicitly permitted unary nodes.
Its rank obeys exactly the DP budget rules, and its cost is exactly the derivation cost.

Apply \cref{prop:reduction} to obtain a reduced canonical BET of rank at most $k$ and cost no larger than the original derivation.
It follows that
\[
 \gamma_k(H)\le D_k(E,V).
\]
Together, the two inequalities prove the equality.
\end{proof}

\section*{AI Disclosure}

The proof ideas, arguments, and overall approach presented in this work are entirely those of the authors.
ChatGPT was used as an auxiliary tool to check the arguments and confirm that the authors' ideas could be rigorously developed into complete proofs.
It was also used to assist in the preparation and refinement of the manuscript.
The authors take full responsibility for all mathematical content and claims.


\begin{thebibliography}{99}

\bibitem{KPR23}
Balagopal Komarath, Anurag Pandey, and C.~S. Rahul.
\newblock Monotone arithmetic complexity of graph homomorphism polynomials.
\newblock \emph{Algorithmica}, 85(9):2554--2579, 2023.
\newblock \doi{10.1007/s00453-023-01108-0}.

\bibitem{KN26}
Balagopal Komarath and Rohit Narayanan.
\newblock Monotone bounded depth formula complexity of graph homomorphism polynomials.
\newblock In \emph{51st International Symposium on Mathematical Foundations of Computer Science (MFCS 2026)}, volume 386 of \emph{Leibniz International Proceedings in Informatics}, pages 58:1--58:13.
Schloss Dagstuhl -- Leibniz-Zentrum f\"ur Informatik, 2026.
\newblock \doi{10.4230/LIPIcs.MFCS.2026.58}.

\bibitem{BCCD25}
C.~S. Bhargav, Shiteng Chen, Radu Curticapean, and Prateek Dwivedi.
\newblock Monotone bounded-depth complexity of homomorphism polynomials.
\newblock In \emph{50th International Symposium on Mathematical Foundations of Computer Science (MFCS 2025)}, volume 345 of \emph{Leibniz International Proceedings in Informatics}, pages 19:1--19:18.
Schloss Dagstuhl -- Leibniz-Zentrum f\"ur Informatik, 2025.
\newblock \doi{10.4230/LIPIcs.MFCS.2025.19}.

\bibitem{Snir80}
Marc Snir.
\newblock On the size complexity of monotone formulas.
\newblock In \emph{Automata, Languages and Programming (ICALP 1980)}, volume 85 of \emph{Lecture Notes in Computer Science}, pages 621--631.
Springer, 1980.
\newblock \href{https://doi.org/10.1007/3-540-10003-2_103}{doi:10.1007/3-540-10003-2\_103}.

\bibitem{HY16}
Pavel Hrube\v{s} and Amir Yehudayoff.
\newblock On isoperimetric profiles and computational complexity.
\newblock In \emph{43rd International Colloquium on Automata, Languages, and Programming (ICALP 2016)}, volume 55 of \emph{Leibniz International Proceedings in Informatics}, pages 89:1--89:12.
Schloss Dagstuhl -- Leibniz-Zentrum f\"ur Informatik, 2016.
\newblock \doi{10.4230/LIPIcs.ICALP.2016.89}.

\bibitem{AJS09}
V.~Arvind, Pushkar S.~Joglekar, and Srikanth Srinivasan.
\newblock On lower bounds for constant width arithmetic circuits.
\newblock In \emph{Algorithms and Computation (ISAAC 2009)}, pages 637--646.
Springer, 2009.
\newblock \href{https://doi.org/10.1007/978-3-642-10631-6_65}{doi:10.1007/978-3-642-10631-6\_65}.
\newblock Preprint: \url{https://arxiv.org/abs/0907.3780}.

\bibitem{DR26}
Julian D\"orfler and Alexander Rogovskyy.
\newblock A width hierarchy of monotone algebraic branching programs.
\newblock \href{https://arxiv.org/abs/2611.06608}{arXiv:2611.06608}, 2026.

\bibitem{BC92}
Michael Ben-Or and Richard Cleve.
\newblock Computing algebraic formulas using a constant number of registers.
\newblock \emph{SIAM Journal on Computing}, 21(1):54--58, 1992.
\newblock \doi{10.1137/0221006}.

\bibitem{AW16}
Eric Allender and Fengming Wang.
\newblock On the power of algebraic branching programs of width two.
\newblock \emph{Computational Complexity}, 25(1):217--253, 2016.
\newblock \doi{10.1007/s00037-015-0114-7}.

\bibitem{BIZ18}
Karl Bringmann, Christian Ikenmeyer, and Jeroen Zuiddam.
\newblock On algebraic branching programs of small width.
\newblock \emph{Journal of the ACM}, 65(5):32:1--32:29, 2018.
\newblock \doi{10.1145/3209663}.

\bibitem{BIMPS20}
Markus Bl\"aser, Christian Ikenmeyer, Meena Mahajan, Anurag Pandey, and Nitin Saurabh.
\newblock Algebraic branching programs, border complexity, and tangent spaces.
\newblock In \emph{35th Computational Complexity Conference (CCC 2020)}, volume 169 of \emph{Leibniz International Proceedings in Informatics}, pages 21:1--21:24.
Schloss Dagstuhl -- Leibniz-Zentrum f\"ur Informatik, 2020.
\newblock \doi{10.4230/LIPIcs.CCC.2020.21}.

\bibitem{DIKMNT24}
Pranjal Dutta, Christian Ikenmeyer, Balagopal Komarath, Harshil Mittal, Saraswati Girish Nanoti, and Dhara Thakkar.
\newblock On the power of border width-2 ABPs over fields of characteristic 2.
\newblock In \emph{41st International Symposium on Theoretical Aspects of Computer Science (STACS 2024)}.
Schloss Dagstuhl -- Leibniz-Zentrum f\"ur Informatik, 2024.
\newblock \doi{10.4230/LIPIcs.STACS.2024.31}.

\bibitem{Nisan91}
Noam Nisan.
\newblock Lower bounds for non-commutative computation.
\newblock In \emph{Proceedings of the Twenty-Third Annual ACM Symposium on Theory of Computing (STOC 1991)}, pages 410--418.
ACM, 1991.
\newblock \doi{10.1145/103418.103462}.

\bibitem{FS13}
Michael A.~Forbes and Amir Shpilka.
\newblock Quasipolynomial-time identity testing of non-commutative and read-once oblivious algebraic branching programs.
\newblock In \emph{54th Annual IEEE Symposium on Foundations of Computer Science (FOCS 2013)}, pages 243--252.
IEEE, 2013.
\newblock \doi{10.1109/FOCS.2013.34}.

\bibitem{NM06}
Jaroslav Ne\v{s}et\v{r}il and Patrice Ossona de Mendez.
\newblock Tree-depth, subgraph coloring and homomorphism bounds.
\newblock \emph{European Journal of Combinatorics}, 27(6):1022--1041, 2006.
\newblock \doi{10.1016/j.ejc.2005.01.010}.

\end{thebibliography}
\end{document}